\documentclass[]{gtech}
\usepackage{latexml}
\usepackage{amsmath,amssymb}
\usepackage{array}     
\usepackage{tabularx} 
\usepackage{multirow,bigdelim}
\usepackage{longtable}

\usepackage{wrapfig}
\usepackage[most]{tcolorbox}
\usepackage[table]{xcolor} 
\usepackage{url}
\usepackage{caption}
\usepackage{pifont}
\usepackage{makecell}
\usepackage{fontawesome5}
\usepackage{bbding}
\usepackage{multicol}
\usepackage{graphicx}
\usepackage{microtype}
\usepackage{enumitem}
\usepackage{tikz}
\usepackage{placeins}
\usepackage{CJKutf8}
\usepackage{flafter}
\usetikzlibrary{arrows.meta,positioning,fit,calc}
\usepackage{pdfrender}

\usepackage{tabularx}
\usepackage{array}

\makeatletter
\@ifpackageloaded{natbib}{}{\usepackage[authoryear,round,sort]{natbib}}
\AtBeginDocument{%
  \@ifundefined{NAT@longnamesfalse}{}{\NAT@longnamesfalse}%
  \def\NAT@sort{\@ne}%
  \setcitestyle{authoryear,round,semicolon,aysep={,},yysep={,}}%
  \let\cite\citep
}
\makeatother

\ifdefined\DeclareUnicodeCharacter
  \DeclareUnicodeCharacter{FF0C}{,}
\fi

\renewcommand{\title}[1]{%
  \newcommand{\titlelist}{{\fontsize{15.5}{18}\selectfont\fontfamily{optimistic}\fontseries{m}\selectfont #1}}}

\definecolor{prompt}{HTML}{5F84E4}
\definecolor{img}{HTML}{820100}

\newlength\savewidth

\newtcolorbox{designbox}[1][]{
  enhanced,
  breakable,
  colback=blue!2,
  colframe=blue!40!black,
  boxrule=0.5pt,
  arc=2pt,
  left=6pt,
  right=6pt,
  top=5pt,
  bottom=5pt,
  #1
}

\providecommand{\EvalTableSetup}{%
  \centering
  \fontencoding{T1}\fontfamily{ptm}\fontsize{9}{11}\selectfont
  \setlength{\tabcolsep}{3pt}%
  \renewcommand{\arraystretch}{1.12}%
  \captionsetup{justification=centering,singlelinecheck=false,skip=6pt}%
  \setlength{\aboverulesep}{0.45ex}%
  \setlength{\belowrulesep}{0.45ex}}

\title{\textcolor[HTML]{0369FF}{GroovaMusic}: An End-to-End Music Generation Agent Built Around a Stable Autoregressive Text-to-Music Model with Continuous Representations}

\IfFileExists{/usr/share/fonts/truetype/msttcorefonts/Times_New_Roman.ttf}{%
  \pdfmapline{=ec-qtmr </usr/share/fonts/truetype/msttcorefonts/Times_New_Roman.ttf <T1-WGL4.enc}%
}{}
\renewcommand{\authorformat}[2][]{{%
  \fontfamily{qtm}\fontseries{m}\fontsize{10.95}{14}\selectfont #2$^{#1}$}}
\author[]{
  Zhiyu Cui$^{\dagger}$,
  Guobin Ma$^{\dagger}$,
  Yiyuan Peng$^{\dagger}$,
  Ruian Tie$^{\dagger}$,
  Lifang Wang$^{\dagger}$,
  Xinda Wu$^{\dagger}$, 
  Haoyu Wang, 
  Fangqing~Teng,  
  Huan Wang,
  Guochen Yu,
  Yuan Zhou, 
  Jinjie Gu, 
  Wei Cai,
  Xie Chen,
  Shuai Wang,
  Lei Xie,
  Pengcheng Zhu\textsuperscript{*}
  \\[5.73pt]
  \makebox[\linewidth][c]{\raisebox{2.15pt}{Groova Team, Ant Group}}%
}
\AtBeginDocument{%
  \begin{NoHyper}
  \footnotetext{$^{\dagger}$~Equal contribution, listed in alphabetical order based on last name.\quad\textsuperscript{*}Corresponding author (\texttt{anling.zpc@antgroup.com}).}%
  \end{NoHyper}
}

\vspace{-10em}

\abstract{%
\vspace*{-1em}%
\fontsize{11}{13.2}\selectfont\textbf{Abstract.}\enspace
In this report, we introduce GroovaMusic, an end-to-end music generation agent comprising two components: \emph{\textbf{Composer}} and \emph{\textbf{Producer}}. Composer, an automated inference harness, converts multimodal user requests into model-specific style prompts and structured lyrics, and optionally generates, verifies, and corrects ABC scores for melodic refinement. Producer is an autoregressive text-to-music model that uses continuous music representations to avoid quantization-induced loss of fine-grained acoustic details. Autoregression can promote long-term musical coherence and naturally support streaming inference, potentially reducing time to first audio. However, predicting continuous representations autoregressively can lead to error accumulation, progressively degrading generation quality and even causing collapse in the latter half of a piece. This issue is particularly acute in music generation, as models must capture complex acoustic structures and long-range dependencies across multiple timescales. To address this challenge, we combine a semantically rich music representation, supervision and perturbation techniques during pre-training, ABC-based chain-of-thought reasoning, and multiple rounds of reinforcement learning. Experiments demonstrate that these strategies improve optimization stability and mitigate generation collapse. GroovaMusic also achieves strong performance on several objective metrics and receives favorable subjective ratings from our in-house experts.
}

\definecolor{ProjectLabelColor}{HTML}{000000}
\definecolor{ProjectLinkColor}{HTML}{0064E0}

\newlength{\ProjectResourceWidth}
\newcommand{\ProjectLinks}{%
  \begingroup
  \normalfont\fontsize{9.5}{12.5}\selectfont
  \setlength{\parindent}{0pt}%
  \setlength{\parskip}{0pt}%
  \renewcommand{\arraystretch}{1.08}%
  \settowidth{\ProjectResourceWidth}{\textnormal{The code will be released as open source soon.}}%
  \noindent

  \begin{tabular}{@{}c@{\hspace{0.5em}}l@{}}
    \href{https://github.com/inclusionAI/GroovaMusic}{%
        \raisebox{-0.15em}{%
            \textcolor{black}{\resizebox{!}{1.05em}{\faGithub}}%
        }%
    }
    &
    \url{https://github.com/inclusionAI/GroovaMusic}
    \\
    \href{https://huggingface.co/inclusionAI/GroovaMusic}{%
        \raisebox{-0.15em}{%
            \includegraphics[height=1.05em]{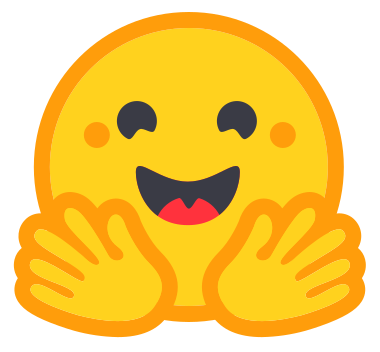}%
        }%
    }
    &
    \url{https://huggingface.co/inclusionAI/GroovaMusic}
  \end{tabular}\par
  
  \endgroup
}

\newlength{\ProjectLogoRaise}
\newcommand{\ProjectFooter}{%
  \noindent
  \begin{minipage}[c]{\dimexpr\linewidth-2.6cm\relax}
    \ProjectLinks
  \end{minipage}%
  \hfill
  \begin{minipage}[c]{2cm}
    \centering
    \raisebox{\ProjectLogoRaise}[\height][\depth]{%
      \includegraphics[width=\linewidth]{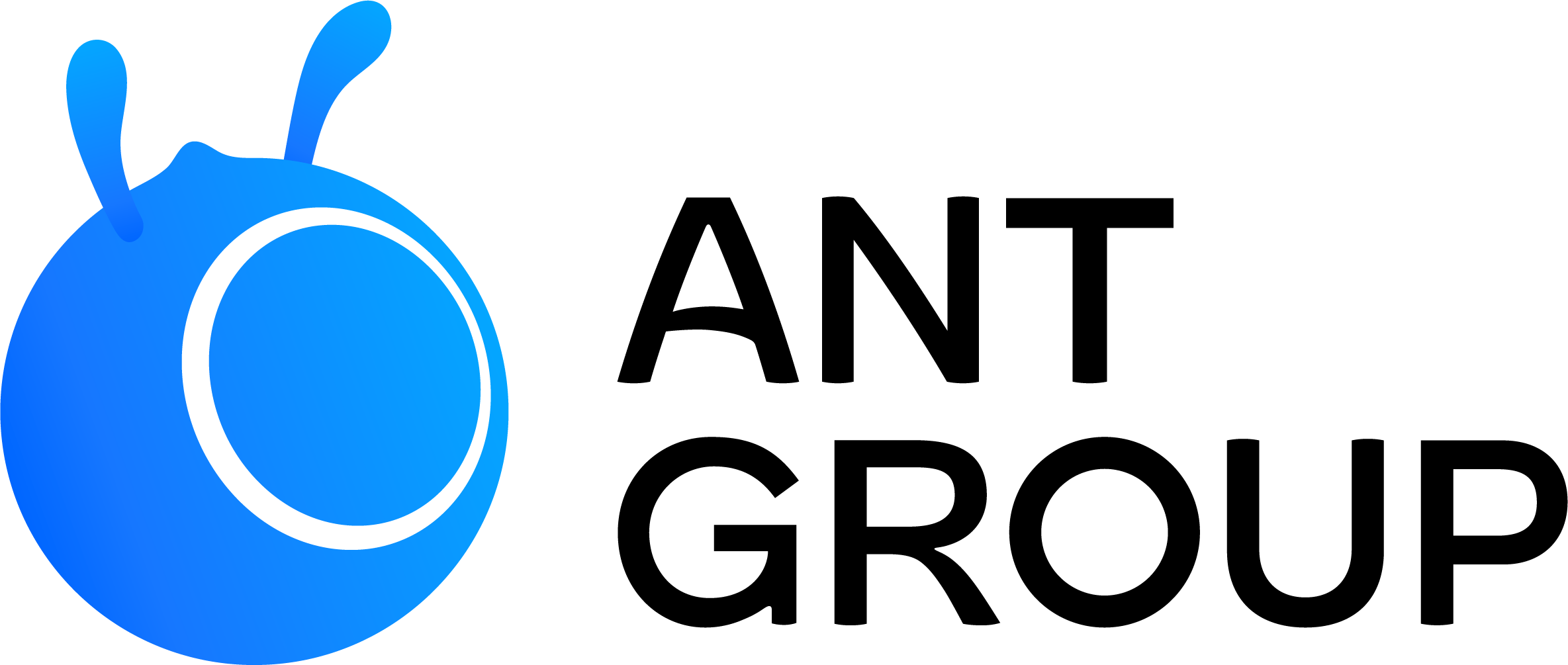}%
    }
  \end{minipage}\par
}

\date{}
\ifdefined\gtechdatalist
  \renewcommand{\gtechdatalist}{}%
\fi
\iflatexml
\else
  \patchcmd{\mymaketitle}%
    {\includegraphics[width=2cm]{assets/logoant.png}}%
    {}{}%
    {\PackageWarning{GroovaMusic}{Fixed title logo not found}}%
  \renewcommand{\gtechdatalist}{\ProjectFooter}%
\fi

\begin{document}
\maketitle
\iflatexml
  \begin{tcolorbox}[
    colback=cyan!7!white,
    colframe=cyan!7!white,
    boxrule=0pt,
    arc=10pt,
    left=12pt,right=12pt,top=8pt,bottom=8pt
  ]
    \ProjectFooter
  \end{tcolorbox}
\fi

\begin{figure}[!htbp]
   \centering
   \newsavebox{\evalPanels}
   \sbox{\evalPanels}{\includegraphics[height=0.29\textheight,keepaspectratio]{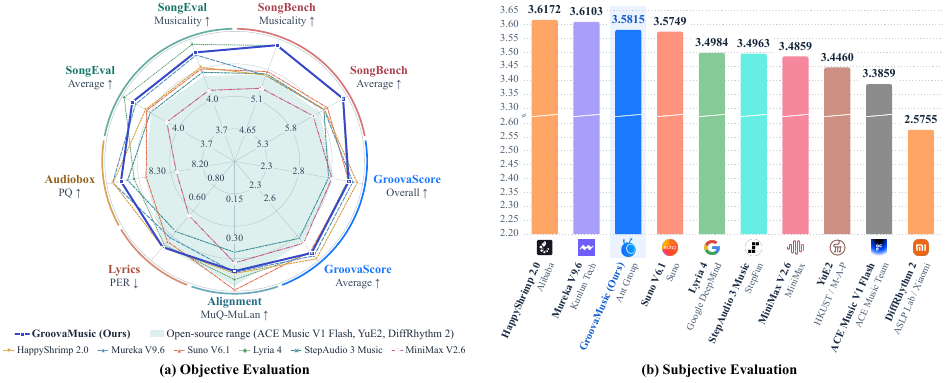}}%
   \begin{tikzpicture}[inner sep=0pt,outer sep=0pt,anchor=south west]
     \def\panelTitleHeight{10.5pt}
     \path[use as bounding box] (0,0) rectangle (\wd\evalPanels,\ht\evalPanels);
     \begin{scope}
       \clip (0,\panelTitleHeight) rectangle (\wd\evalPanels,\ht\evalPanels);
       \node at (0,0) {\usebox{\evalPanels}};
     \end{scope}
     \begin{scope}[yshift=-4pt]
       \clip (0,0) rectangle (\wd\evalPanels,\panelTitleHeight);
       \node at (0,0) {\usebox{\evalPanels}};
     \end{scope}
   \end{tikzpicture}
   \caption{Comparison of GroovaMusic with commercial and open-source text-to-music systems.}
   \label{fig:model_average_rankings}
\end{figure}

\clearpage
\FloatBarrier
\section{Introduction}
\label{sec:introduction}
Recent advances in text-to-music generation have enabled models to synthesize full-length songs with expressive vocals and rich instrumental accompaniment from natural language descriptions and lyrics~\citep{lei2025levo,xu2026qwen,feng2026stepaudio}. However, AI-generated music still faces several challenges. At the compositional level, generated music can exhibit limited melodic variation and development, insufficient contrast between structural sections, and monotonous or poorly coordinated instrumental arrangements~\citep{duan2026sketchsong,wu2026songbench}. At the vocal level, generated singing is prone to mispronunciation and poor articulation, while dense accompaniment can obscure vocals and reduce lyric intelligibility~\citep{yuan2026yue,lei2025levo}. Moreover, some models exhibit a preference for a narrow range of harmonic progressions and structural patterns, limiting compositional diversity~\citep{dalmazzo2026form}. Generating distinctive and memorable melodic hooks remains a further challenge~\citep{yuan2026yue2,yao2025songeval}.

Addressing these challenges requires modeling musical dependencies across multiple temporal scales. Non-autoregressive (NAR) models, such as MusicFlow~\citep{prajwal2024musicflow}, Stable Audio~\citep{gm240204825}, DiffRhythm~\citep{ning2025diffrhythm} and ACE-Step~\citep{gm250600045}, are well suited to this task, as they jointly refine the entire sequence of audio latents, allowing each position to access both preceding and subsequent musical context. However, iterative denoising over the full sequence incurs substantial computational costs and precludes streaming inference. More importantly, NAR models typically require a predefined duration, which is difficult to estimate from lyrics and style prompts alone. This constraint can limit compositional diversity and compromise musicality. An alternative is chunk-wise NAR generation, which eliminates the need for a predefined duration by allowing the model to predict when to stop. DiffRhythm~2~\citep{jiang2025diffrhythm}, for example, employs block flow matching to generate successive two-second chunks autoregressively while jointly refining all frames within each chunk. Nevertheless, it still relies on a fixed chunk size for partitioning, ignoring the non-uniform modeling difficulty across the sequence, which can cause unstable velocity estimation in challenging regions~\citep{wang2026tcdbi}. Moreover, updating the autoregressive context only at chunk boundaries limits the temporal granularity of conditioning, potentially compromising lyric intelligibility and alignment.

With context revised at every decoding step, autoregressive (AR) models naturally support streaming generation and enable finer-grained temporal modeling, potentially improving lyric alignment and vocal–instrumental synchronization. MusicLM~\citep{agostinelli2023musiclm} adopts a hierarchical architecture that sequentially predicts semantic and acoustic tokens. MusicGen~\citep{copet2023musicgen} simplifies this architecture by interleaving tokens from multiple codebooks within a single Transformer. YuE~\citep{yuan2026yue} further introduces track-decoupled next-token prediction to separately model vocals and accompaniment, improving lyric intelligibility in complex musical mixtures. However, conditioning each prediction on previously generated tokens makes AR models vulnerable to error accumulation over long sequences, while the quantization loss introduced by discrete tokenization can be particularly detrimental to music generation, where faithfully reproducing expressive vocals and diverse instrumental timbres requires preserving fine-grained acoustic details.

To mitigate the impact of quantization loss on acoustic fidelity, recent studies have augmented AR models with NAR diffusion-based acoustic decoders. LeVo~\citep{lei2025levo}, ACE-Step~1.5~\citep{gong2026acestep}, and Qwen-Music~\citep{xu2026qwen} employ a non-autoregressive diffusion Transformer (DiT) to synthesize continuous acoustic latents conditioned on discrete music tokens. This hybrid architecture allows the AR model to focus on musical composition while delegating fine-grained acoustic rendering to the DiT. StepAudio~3 Music~\citep{feng2026stepaudio} and YuE2~\citep{yuan2026yue2} further incorporate explicit musical planning by generating symbolic scores in ABC notation to specify melody and harmony before predicting music tokens. However, full-sequence diffusion decoding precludes end-to-end streaming, while a separately trained decoder neither simplifies nor directly stabilizes AR training. Despite its ability to synthesize plausible acoustic details, the decoder may still propagate upstream prediction errors and cannot reliably recover information lost during quantization~\citep{feng2026stepaudio}.

Directly modeling continuous representations avoids quantization loss. MusicLDM~\citep{gm230801546} simply compresses mel-spectrograms with a variational autoencoder (VAE). Its reconstruction-oriented latents lack an explicit semantic structure, potentially complicating high-fidelity music synthesis. MusicFlow~\citep{prajwal2024musicflow} incorporates continuous semantic features to guide acoustic generation, while Stable Audio 3 ~\citep{evans2026stable} uses a semantic-acoustic autoencoder to preserve both musical semantics and acoustic detail. WanSong~v1.0~\citep{chen2026wansong} predicts vocals and accompaniment separately to reduce learning difficulty. However, this approach requires preparing paired stems for training and may compromise the rhythmic and harmonic coherence between the two tracks. Despite these advances, continuous representations in music generation have predominantly been explored within NAR frameworks. A notable exception is AudioCALM~\citep{liu2026audiocalm}, which employs block-wise autoregressive modeling of continuous latents for universal audio generation. However, its reported experiments demonstrate only clip-level music generation, leaving the model’s performance on full-length song generation unclear. SongBloom~\citep{yang2025songbloom} generates full-length songs by modeling continuous acoustic latents autoregressively across patches. The model still relies on discrete sketch tokens, as it is trained to interleave their prediction with diffusion-based generation of the corresponding acoustic patches. In contrast, autoregressive modeling of continuous representations has demonstrated considerable promise in text-to-speech (TTS) synthesis, as exemplified by ARDiT~\citep{liu2024ardit}, DiTAR~\citep{jia2025ditar}, VoxCPM~\citep{voxcpm2025voxcpm}, and VibeVoice~\citep{peng2026vibevoice}. Nevertheless, stable, fine-grained autoregressive modeling of continuous representations for full-length song generation remains largely unexplored.

In this report, we introduce GroovaMusic, an end-to-end music generation agent comprising two components: \emph{Composer} and \emph{Producer}. Composer serves as an automated inference harness that prepares and verifies the conditioning inputs for Producer. It employs retrieval-augmented generation (RAG) to enrich user queries (textual and optional visual inputs) with relevant musical knowledge, and further incorporates multi-turn dialogue history. A vision–language model (VLM) then jointly generates a style prompt and structured lyrics from the enriched context. For optional symbolic music planning, a large language model (LLM) generates a lead sheet in ABC notation from the style prompt and structured lyrics, followed by automated score verification, correction, and melodic refinement. To the best of our knowledge, Producer is the first to achieve stable, high-quality full-length song generation through fine-grained autoregressive modeling of continuous music representations. Inspired by VoxCPM, GroovaMusic-Producer comprises a causal language model (CLM) and a history-aware flow head (HA-FlowHead). 

To mitigate error accumulation in both the CLM's long-range context and the HA-FlowHead's local acoustic history, we combine a semantically rich continuous music representation with a set of complementary training strategies. Our representation explicitly encodes melody, harmony, and lyrical content while preserving fine-grained acoustic details, thereby simplifying autoregressive modeling. Pre-training begins with an understanding-before-generation strategy to align musical and textual representations, followed by a curriculum that progresses from short clips to full-length songs. The CLM receives multi-horizon auxiliary supervision through music semantic tokens derived from an index backpropagation quantization (IBQ) codebook trained on our continuous music representations. To reduce the HA-FlowHead’s reliance on potentially inaccurate past predictions, we inject time-dependent noise into its acoustic history. During post-training, we first conduct supervised fine-tuning (SFT) on a high-quality, genre-balanced corpus to improve overall performance. Multiple rounds of direct preference optimization (DPO) then align the model with human preferences. We also propose Group-Relative Degradation-Aware Optimization (GRDO), a reinforcement learning method that leverages segment-level rewards to mitigate quality degradation in the later stages of long-form generation. The resulting agent supports streaming generation of full-length songs at 48 kHz, with textual, visual, and symbolic inputs enabling complementary control over musical style, lyrical content, melody, and harmony. It achieves a time to first audio (TTFA) of 15 seconds, which can be further reduced to under 10 seconds when a score in ABC notation is either provided directly as input or generated in advance.

Our main contributions are summarized as follows.
\begin{itemize}[leftmargin=1.4em,itemsep=2pt,topsep=3pt]
\item \textbf{Stable, low-latency full-length song generation.} To the best of our knowledge, GroovaMusic-Producer is the first model to achieve stable, high-quality full-length song generation through fine-grained autoregressive modeling of continuous representations. It supports structured lyric control, fine-grained style conditioning, and 48~kHz streaming synthesis with a TTFA of approximately 15~seconds.
\item \textbf{Novel pre-training strategies and reinforcement learning.} We develop semantically rich continuous representations and complementary training strategies to stabilize training and mitigate error accumulation. The Two-stage DPO and our proposed reinforcement learning method, GRDO, further improve musicality, style adherence, and long-term generation consistency.
\item \textbf{End-to-end music generation agent.} We develop GroovaMusic-Composer, an automated inference harness that converts multimodal user requests into style prompts and structured lyrics, with optional ABC score generation, verification, correction, and melodic refinement.
\end{itemize}

\section{Model Architecture}
\label{sec: groova-music architecture}

\subsection{System Overview}
\label{sec:end-to-end music generation system overview}
\begin{figure*}[!htbp]
    \centering
    \includegraphics[width=\textwidth]{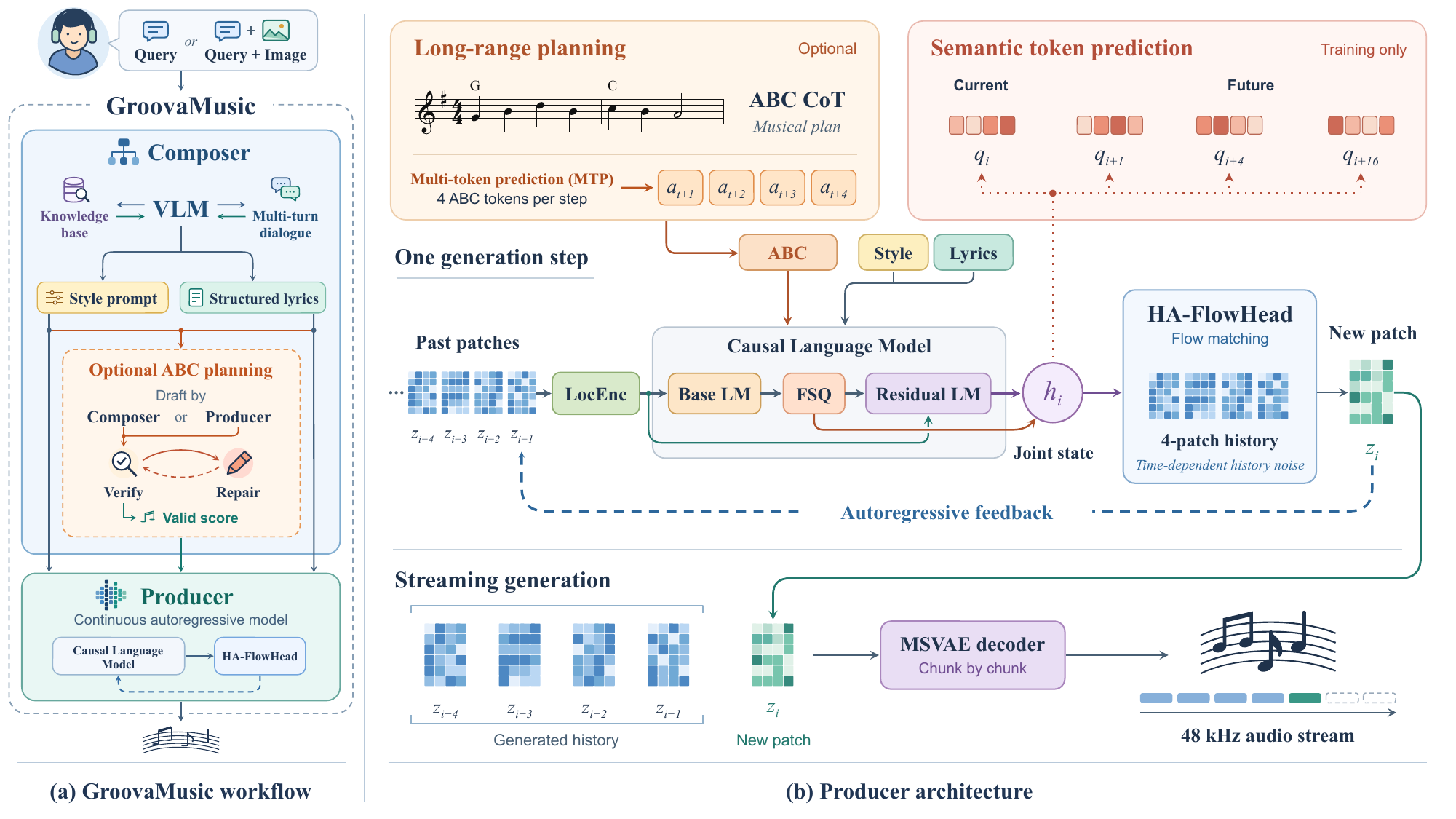}
    \caption{Overview of the end-to-end music generation agent and the Producer architecture of GroovaMusic.}
    \label{fig:overview_GroovaMusic}
\end{figure*}

GroovaMusic is an end-to-end music generation agent designed to produce high-fidelity, long-form music with coherent musical structure and fine-grained acoustic detail. User requests range from brief descriptions of a creative idea to complete lyrics accompanied by detailed musical preferences. Generating a coherent song from such varied inputs requires translating the user's intent into a consistent set of musical conditions. As shown in Figure~\ref{fig:overview_GroovaMusic}, GroovaMusic combines Producer, our continuous autoregressive music generation model, with Composer, which prepares and verifies these conditions.

\begin{itemize}[leftmargin=1.4em,itemsep=2pt,topsep=3pt]
\item \textbf{Producer.} Given a style prompt, structured lyrics, and an optional score in ABC notation, Producer generates music in a semantically rich continuous latent space. Its causal language model captures long-range musical dependencies, while a history-aware flow head (HA-FlowHead) generates successive latent patches via conditional flow matching. Each generated patch is encoded and fed back into the language model. The decoder converts the resulting sequence into a 48 kHz audio stream.

\item \textbf{Composer.} Powered by a separate large language model (LLM), Composer interprets a text request and an optional image, constructs a style prompt for Producer, and generates or refines structured lyrics. When explicit musical planning is enabled, either Composer or Producer can draft the ABC score. Composer checks the score for musical inconsistencies and revises it as needed before Producer generates the music.
\end{itemize}

We first describe the music representations used by Producer and then explain how it models continuous music sequences autoregressively. We then focus on our strategies for controlling error accumulation during long-form generation.

\subsection{Music Representations}
\label{sec:music_representations}

\begin{figure*}[t]
    \centering
    \includegraphics[width=\textwidth]{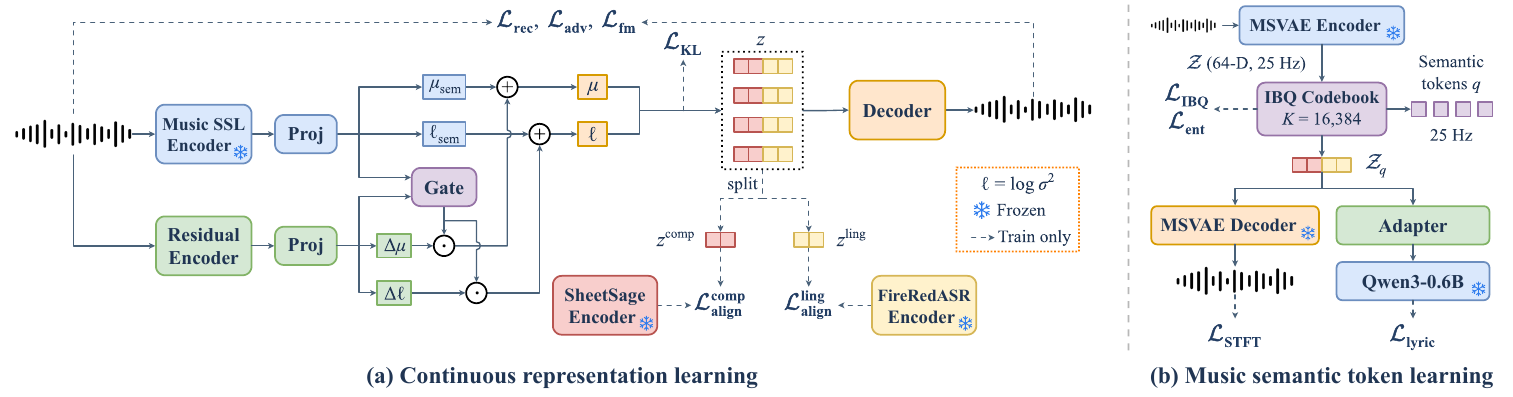}
    \caption{
        Music representation learning in GroovaMusic-Producer.
        (a) MSVAE~\citep{msvae} learns semantically structured continuous latents.
        (b) We derive music semantic tokens from the frozen MSVAE encoder using IBQ with acoustic and lyrical supervision.
        }
    \label{fig:music_representations}
    \vspace{-8pt}
\end{figure*}

A continuous music representation suitable for high-fidelity reconstruction may still be difficult to model autoregressively. Reconstruction objectives alone do not explicitly organize musical content such as melody, harmony, and lyrics in the latent space, leaving the autoregressive model to learn this organization alongside fine-grained acoustic variations. As illustrated in Figure~\ref{fig:music_representations}, we address this challenge by learning a semantically structured continuous representation for music generation and deriving discrete music semantic tokens from it for auxiliary autoregressive supervision.

\paragraph{Continuous music representation.}
We adopt the Music Semantic Variational Autoencoder (MSVAE) ~\citep{msvae} to encode 48\,kHz stereo audio into a sequence of 64-dimensional continuous latents at 25\,Hz. MSVAE derives the base mean and log-variance of the latent posterior from features extracted by a frozen MuQ encoder~\citep{muq}. To incorporate fine-grained acoustic details, a separate acoustic residual encoder predicts bounded residual corrections to both parameters, gated by both semantic and acoustic features. To further organize musical semantics within the latent space, we partition each latent vector into two disjoint 32-dimensional subspaces, $z^{\mathrm{comp}}$ and $z^{\mathrm{ling}}$. During MSVAE training, we align $z^{\mathrm{comp}}$ with features from SheetSage~\citep{sheetsage} to capture melody and harmony, and $z^{\mathrm{ling}}$ with features from FireRedASR~\citep{fireredasr} to capture the linguistic content of singing.

\paragraph{Music semantic tokens.}
While MSVAE provides a semantically structured latent space for continuous generation, the autoregressive backbone receives supervision from the flow matching objective only indirectly through the history-aware flow head. To provide direct semantic supervision, we derive music semantic tokens from the same latent space using Index Backpropagation Quantization (IBQ)~\citep{ibq}. A single codebook with $K=16{,}384$ entries maps each continuous latent frame to the index of the codeword with the highest inner product, yielding a frame-aligned sequence of discrete tokens at 25\,Hz.

For autoregressive modeling, we group four consecutive frames into a continuous patch $z_i \in \mathbb{R}^{4 \times 64}$ and its corresponding semantic tokens $q_i \in \{1,\ldots,K\}^{4}$, each spanning 160\,ms. The continuous patches serve as generation targets, while the music semantic tokens provide auxiliary supervision during training.

\subsection{Producer}
\label{sec:continuous_ar_music}

As shown in Figure~\ref{fig:overview_GroovaMusic}(b), Producer uses each generated patch in two ways. Its embedding updates the long-range context of the causal language model, while the patch itself becomes part of the local acoustic history of HA-FlowHead. Prediction errors can accumulate through both paths, particularly in long-form generation, where arrangements may become repetitive and noise may build up toward the end of a song.

\subsubsection{Causal Language Model}
\label{sec:groovamusic_llm}

Producer's causal language model comprises a Base LM and a Residual LM arranged hierarchically~\citep{voxcpm2025voxcpm}. The Base LM processes the conditioning sequence and embeddings of previous patches, and its output is quantized via finite scalar quantization (FSQ). The Residual LM combines the quantized states with the patch embeddings to model acoustic details. The final hidden state serves as the conditioning state~$h_i$ for HA-FlowHead.

Producer can use a lead sheet in ABC notation as an intermediate musical plan (ABC-CoT) to specify the melody and chord progression that lyrics and style prompts often leave open. We obtain training scores by transcribing recordings with SheetSage2~\citep{yuan2026yue2}.
Since ABC scores for full-length songs often contain long token sequences, we employ multi-token prediction (MTP) to accelerate score generation by predicting four consecutive ABC tokens in parallel from a single hidden state.

\paragraph{Auxiliary supervision by music semantic tokens.} While Producer generates music in a continuous latent space, discrete music semantic tokens provide auxiliary supervision for its language model. Each continuous patch~$z_i$ corresponds to a sequence of $M$ semantic tokens~$\mathbf{q}_i=(q_{i,1},\ldots,q_{i,M})$. Given the conditioning state~$h_i$, a set of auxiliary heads predicts these tokens in parallel. In our experiments, this objective improved structural coherence and the consistency of pronunciation in singing.

Despite these gains, excessive repetition of accompaniment patterns persisted in long-form generation. Supervising only the current patch does not explicitly encourage~$h_i$ to capture how the arrangement will evolve. We therefore extend supervision to future patches by predicting their semantic tokens from the same hidden state~$h_i$. For a prediction offset~$k$ measured in patches and a token position~$j$ within each patch, the auxiliary loss is
\begin{equation}
    \ell_{i,k,j}^{\mathrm{sem}}
    = -\log p_{\theta,k,j}(q_{i+k,j} \mid h_i),
    \qquad k \in \{0,1,4,16\}.
    \label{eq:groovamusic_ibq}
\end{equation}
The offset $k=0$ corresponds to the current patch. We average the loss over valid tokens separately for the current and future patches. Extending supervision to future patches reduced repetitive accompaniment patterns and helped preserve audio quality toward the end of long songs. The auxiliary heads are used only during training.

\subsubsection{History-aware Flow Head}
\label{sec:groovamusic_locdit}

The history-aware flow head (HA-FlowHead) generates each continuous latent patch~$z_i$ via conditional flow matching, given the language model state~$h_i$ and four preceding patches. The local acoustic context helps preserve timbral consistency and rhythmic continuity across patch boundaries. Following DiTAR+~\citep{zhang2026ditarplus}, we adopt hierarchical acoustic masking (HAM) to restrict access to historical patches in shallow layers, encouraging HA-FlowHead to rely on the semantic guidance from~$h_i$ before incorporating local acoustic details in deeper layers.

\paragraph{Time-dependent history noise.}
Beyond controlling access to acoustic history across network layers, we further consider how this reliance should vary over the course of denoising. We hypothesize that early in denoising, when the current patch is dominated by noise, HA-FlowHead may rely excessively on local acoustic patterns in the historical patches, weakening the semantic guidance from~$h_i$ and potentially propagating errors from previous predictions. As denoising progresses, however, fine-grained acoustic cues from the history become increasingly important for maintaining continuity across patch boundaries.

To this end, we perturb the acoustic history as a function of the flow matching timestep~$t$ of the current patch during both training and inference. Let~$H_i$ denote the historical patches standardized using per-channel latent statistics. The perturbed history is given by
\begin{equation}
    \widetilde{H}_i(t)
    = \sqrt{1-\alpha_t^2}\,H_i + \alpha_t\epsilon,
    \qquad \alpha_t = \alpha_{\max}t,
    \label{eq:groovamusic_history_noise}
\end{equation}
where $\epsilon \sim \mathcal{N}(0,I)$ and $\alpha_{\max}=0.5$. We restore the perturbed history to its original scale before feeding it into HA-FlowHead. During inference, we sample a single noise tensor per patch and reuse it throughout the denoising trajectory. As \(t\) decreases from \(1\) to \(0\), the noise scale \(\alpha_t\) decays linearly to zero, allowing HA-FlowHead to recover fine-grained acoustic details from the history.

\subsection{Composer}
\label{sec:composer}
\begin{figure*}[!htbp]
    \centering
    \includegraphics[
        width=\textwidth,
    ]{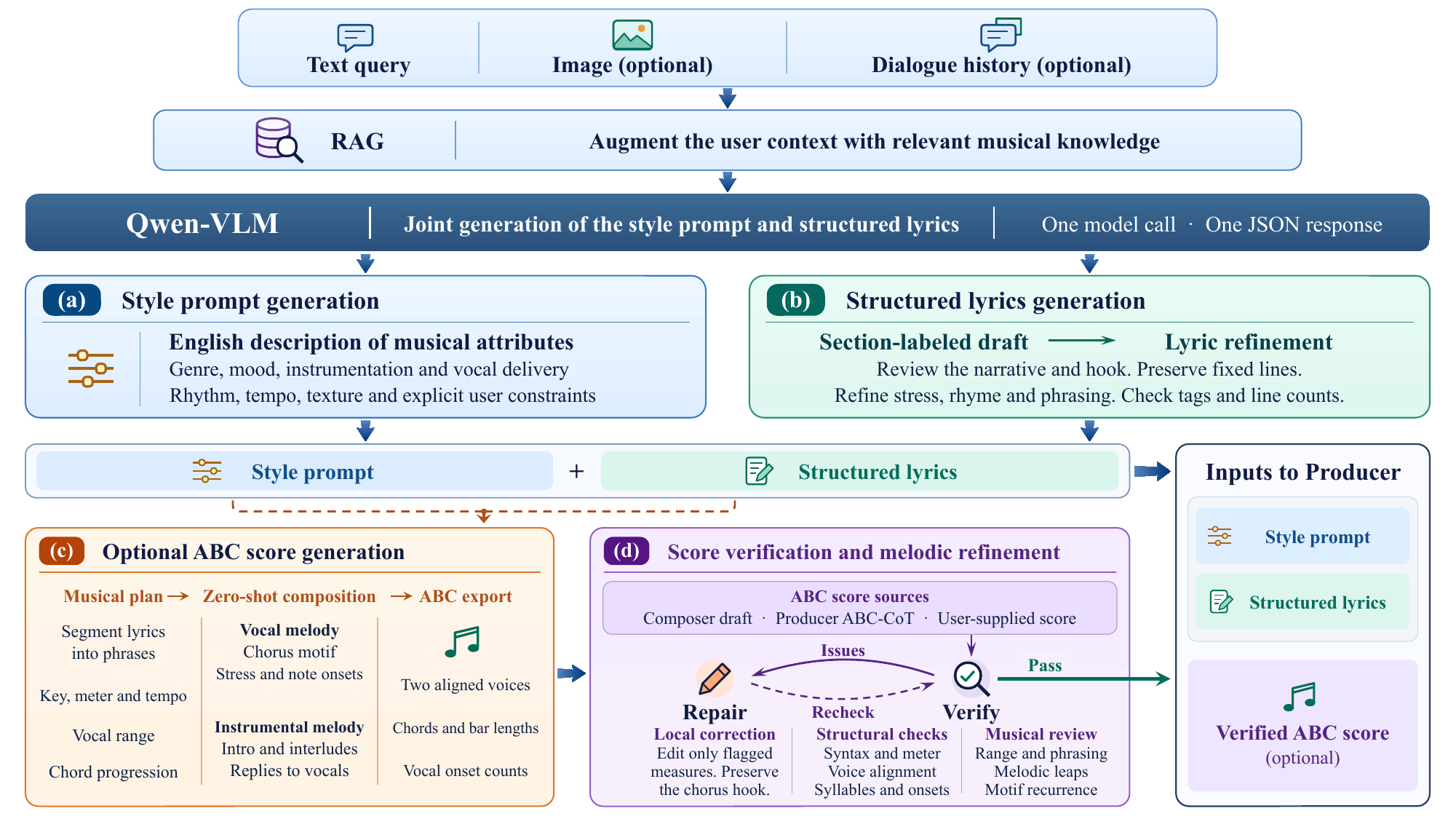}
    \caption{Musical planning and conditioning by Composer. Qwen-VLM jointly generates the style prompt (a) and structured lyrics (b). Optional score generation (c) and verification (d) provide a lead sheet. The dashed arrow marks the recheck after a local edit.}
    \label{fig:composer}
\end{figure*}

For RAG, Composer retrieves musical knowledge using the text query, optional image caption, and dialogue history. A vision--language model (VLM), Qwen3-VL-235B-A22B-Instruct~\citep{qwen2025qwen3vl}, uses these inputs and the retrieved knowledge to generate a style prompt and structured lyrics in one JSON object (Figure~\ref{fig:composer}). For instrumental music, the lyrics field is empty.

\paragraph{(a) Style prompt generation.}
User requests are typically expressed in free-form language and may include additional visual inputs. However, the style prompts used in training follow a more consistent format, describing explicit musical attributes such as genre, tempo, instrumentation, arrangement, and vocal characteristics. To bridge this gap, we employ Qwen3-235B-A22B-Instruct~\citep{yang2025qwen3} to translate user requests, together with images when available, into natural language descriptions closely matching those seen during training. For example, given a photograph of a rain-soaked street at night and the request \emph{``Write a song for my walk home,''} the resulting style prompt could be \emph{``A mellow indie pop song with a slow tempo, soft and intimate vocals, sparse electric piano chords, and subtle brushed drums, creating a quiet and introspective atmosphere.''}

\paragraph{(b) Structured lyrics generation.}
The lyrics field contains a draft organized into sections such as verses and choruses. Even fluent lines can be difficult to sing when their syllable stresses conflict with a recurring melody. Guided by the style prompt, our lyric refinement skill reviews the narrative arc and chorus hook, then adjusts stress, rhyme, and breath placement in editable lines. It preserves lines marked as fixed, checks section tags and line counts, and updates only the lyrics field.

\paragraph{(c) Optional ABC score generation.}
Given a style prompt and structured lyrics from Composer or the user, our zero-shot composition skill generates a lead sheet without retrieving reference scores. It segments the lyrics into phrases and plans the key, meter, tempo, vocal range, and chord progression. The vocal and instrumental parts share this harmonic plan. The vocal melody aligns the chorus motif with syllable stress, while the instrumental part supplies interludes and responses during vocal rests. We encode both voices in ABC notation with chord symbols above the vocal staff.

\paragraph{(d) Score verification and melodic refinement.}
Composer checks scores from three sources: those drafted by its own composition skill, those generated by Producer as ABC-CoT, and those supplied by the user. Even a single incomplete measure can shift one voice relative to the other, so we check ABC syntax, bar durations, voice alignment, and the correspondence between syllables and vocal onsets, accounting for ties and melismas. Musical review considers range, phrasing, and motif recurrence. A large leap into the chorus, for instance, may be intentional rather than an error. Composer preserves the hook during local edits, compares the revision with the original, and rechecks both voices to reject edits that introduce new errors.

\section{Data Pipeline}
\begin{figure*}[!htbp]
    \centering
    \includegraphics[width=\textwidth]{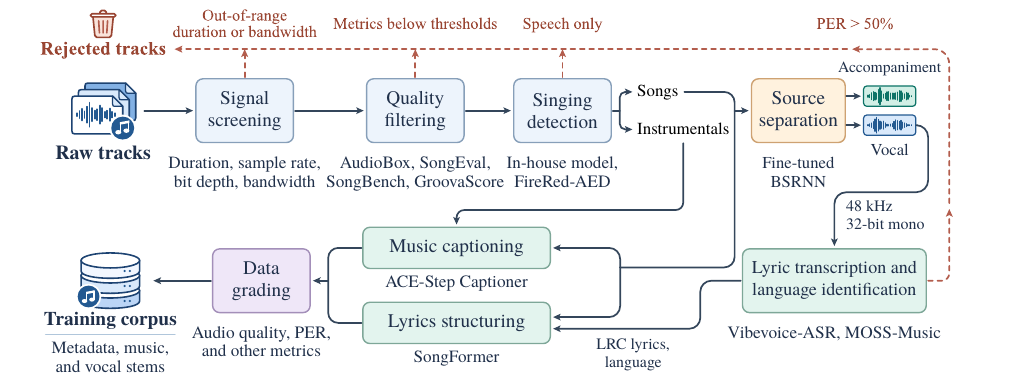}
    \caption{The automated pipeline for large-scale music data processing.}
    \label{fig:data_pipeline}
\end{figure*}

The scale and quality of the training data are critical for both training stability and model performance in text-to-music generation. Beyond audio fidelity, data quality encompasses the accuracy and completeness of annotations, including lyric transcriptions, musical attributes, descriptions of instrumental arrangements and vocal performances, and song structure. Building a high-quality music corpus at scale therefore requires an efficient and fully automated pipeline (Figure~\ref{fig:data_pipeline}) for data processing and annotation.

\paragraph{Data Filtering.}
\label{sec:data_filtering}
We retain only tracks whose duration falls within a predefined range and whose effective sampling rate is at least 32\,kHz. We then use open-source evaluators, Audiobox Aesthetics~\citep{tjandra2025audiobox}, SongEval~\citep{yao2025songeval}, SongBench~\citep{wu2026songbench}, and GroovaScore~\citep{wu2026groovascore}, to assess each track across multiple acoustic and musical dimensions. A track will be discarded if any score falls below the threshold for that dimension. Finally, we combine the open-source audio event detector FireRed-AED~\citep{xu2026fireredasr2s} with an in-house singing detector to exclude speech-only recordings and distinguish songs from instrumental tracks.

\paragraph{Data Annotation.}
\label{sec:data_annotation}
For each song, we isolate the vocal stem using a fine-tuned music source separation model called BSRNN~\citep{luo2022bsrnn}. An in-house model identifies the language of the vocals. Two open-source automatic speech recognition (ASR) models, VibeVoice-ASR~\citep{peng2026vibevoiceasr} and MOSS-Music~\citep{mossmusic2026}, independently transcribe the vocal stem. We measure the disagreement between the two transcriptions using the phoneme error rate (PER) and discard songs with a PER above 50\%.
For both songs and instrumental tracks, the ACE-Step Captioner~\citep{gong2026acestep} generates a style prompt from the full recording. The prompt describes the track's instrumentation and arrangement, as well as the vocal performance when present.
For songs, we also use SongFormer~\citep{hao2025songformer} to identify section boundaries and labels in the full mix. Using timestamped lyrics in LRC format, we align each lyric line with its corresponding section to produce structured lyrics.

\paragraph{Data Grading.}
Each annotated track is assigned a quality score based on metrics from SongBench, Audiobox, and GroovaScore. The assessment considers audio fidelity for all tracks and additionally incorporates PER for songs. We rank the tracks by their scores and discard the lowest-scoring 5\%. The remaining tracks are partitioned into five quality tiers (Q1–Q5, in descending order of quality) using the 95th, 75th, 50th, and 25th percentiles of the original score distribution as thresholds. Finally, we store each retained track together with its annotations, quality grade and, for songs, separated vocal stem.

\section{Training}
\label{sec:training}

The training of Producer comprises three stages: music representation learning, pre-training, and post-training. We first train the music representation models to provide continuous acoustic representations and discrete semantic tokens. During pre-training, we progressively develop musical understanding and long-form generation capabilities through quality-based data annealing and curriculum learning. Post-training further refines generation quality and controllability through supervised fine-tuning (SFT), followed by direct preference optimization (DPO) to align the model with human musical preferences.

\subsection{Music Representation Training}
\label{sec:msvae_train}

\paragraph{Continuous representation learning.}
We first train MSVAE on approximately one million tracks, randomly sampling 4-second segments of 48\,kHz stereo audio. We freeze the MuQ, SheetSage, and FireRedASR encoders and combine multi-resolution spectral reconstruction with adversarial and feature matching losses, KL regularization, and dual-stream semantic alignment. We further penalize cross-covariance between the two latent subspaces to reduce redundancy and introduce an auxiliary interchannel level difference (ILD) prediction task to preserve stereo spatial cues.

\paragraph{Music semantic token learning.}
We then freeze the pre-trained MSVAE encoder and decoder to preserve the learned continuous latent space, and train the IBQ codebook on music segments ranging from 4 to 12 seconds. We decode the quantized latents and compute multi-resolution STFT reconstruction losses on the left and right channels as well as their sum and difference. We combine these reconstruction losses with the IBQ quantization loss and entropy regularization. To encourage the music semantic tokens to retain lyrical content, we project the quantized latents into the embedding space of a frozen Qwen3-0.6B through a lightweight adapter and use the projected embeddings as an audio prefix for autoregressive lyric prediction. We apply cross-entropy loss to the lyric tokens and update only the codebook and the adapter during this stage.

\subsection{Pre-training}
\label{sec:pretrain}

During pre-training, we first focus on music understanding to initialize Producer's local encoder (LocEnc) and Base LM. We then progressively extend the training context from short segments to full songs before shifting the training distribution toward higher-quality music. We also incorporate ABC-CoT on a subset of samples through next-token prediction of ABC sequences, enabling both direct and ABC-guided music generation.

\paragraph{Music understanding for initialization.}
To establish an initial alignment between continuous music representations and textual semantics, we first train the model to predict style descriptions and lyrics from music. We initialize the Base LM from Qwen2.5-1.5B~\citep{qwen2024qwen25} and jointly train it with the LocEnc on 100K hours of music. We subsequently transfer the pre-trained LocEnc and Base LM weights to Producer, initialize the Residual LM and HA-FlowHead, and switch the training objective entirely to music generation. We observed faster convergence with this initialization than without it.

\paragraph{Curriculum learning.}
Conditioning HA-FlowHead on four historical patches from the outset leads to repetitive accompaniment patterns. We hypothesize that longer acoustic histories encourage excessive reliance on local patterns early in training, which weakens the semantic guidance from the language model. We therefore start with a shorter acoustic history and extend it to the full window. Throughout this curriculum, we train on short, fixed-duration segments. This curriculum reduces repetitive accompaniment and improves both generation stability and musicality. 

Once the acoustic history has been extended to the full window, we sample segments of varying durations, progressively shifting the sampling distribution toward longer segments until all training samples are full songs. Throughout the curriculum, we use all five quality tiers (Q1--Q5) defined in the data pipeline.

\paragraph{Quality-based data annealing.}
Following curriculum learning, we progressively exclude lower-quality tiers until only Q1 remains. We maintain full-song training throughout this process, gradually shifting the emphasis from broad musical coverage to high-quality generation.

\subsection{Post-training}
\label{sec:Post-training}

While pre-training equips the model with broad music generation capabilities across diverse genres and styles, it remains challenging to generate full-length songs with consistent audio quality, strong musicality, and faithful adherence to user instructions.

To address these challenges, we adopt a three-stage progressive post-training pipeline comprising high-quality supervised fine-tuning (SFT), two-stage direct preference optimization (DPO), and Group-Relative Degradation-Aware Optimization (GRDO). We first perform SFT on carefully curated high-quality songs to establish a strong generation prior with high audio fidelity and reliable style control. We then combine offline and semi-online DPO to progressively align the model with human musical preferences and improve generation consistency through iterative preference learning. Finally, we introduce GRDO to explicitly address temporal quality degradation through segment-level reward modeling and temporal credit assignment, aiming to maintain consistent generation quality throughout each song.

\paragraph{High-Quality SFT.}
We fine-tune the pre-trained model on a curated subset of high-quality songs from the pre-training corpus to improve audio quality and adherence to style prompts. We select songs based on audio fidelity, musicality, and caption quality, with particular emphasis on the alignment between captions and musical content. The selected songs span 14 broad genre categories, and we rebalance the distribution to avoid over-representing dominant genres during fine-tuning.

\paragraph{Two-Stage DPO.}
Despite the improvements achieved through SFT, songs generated from identical prompts and lyrics still exhibit considerable variability in audio quality, musicality, and style adherence. To address these limitations, we adopt a two-stage DPO framework consisting of offline and semi-online optimization.

\begin{itemize}
    \item Offline DPO.
    To improve generation stability and musical coherence, we construct preference pairs by ranking candidate songs according to their predicted mean opinion scores (MOS).
    
    Autoregressive music generation is susceptible to error accumulation over long sequences, which can lead to progressive degradation in musical coherence and audio quality. To mitigate this issue, we introduce a temporal loss weighting strategy that dynamically balances the DPO and SFT objectives across temporal windows. Specifically, we assign greater weight to the DPO loss in earlier segments to encourage preference alignment and progressively increase the relative weight of the SFT loss in later segments to regularize
    generation and mitigate the effects of accumulated errors.
    
    Formally, we introduce a dynamic temporal window parameterized by a randomly sampled decay onset $\tau$ and decay duration $\Delta$. The temporal weighting function is defined as
    \begin{equation}
        w(t) =
        \begin{cases}
            1, & t \leq \tau, \\[4pt]
            1 - \dfrac{t-\tau}{\Delta},
            & \tau < t < \tau + \Delta, \\[6pt]
            0, & t \geq \tau + \Delta,
        \end{cases}
        \label{eq:temporal_weight}
    \end{equation}
    where $t$ denotes the elapsed audio time. Both $\tau$ and $\Delta$ are independently sampled
    from predefined uniform distributions at each optimization step, allowing the temporal window to vary dynamically throughout training and avoiding a fixed transition boundary.
    
    The resulting time-weighted objective for latent audio generation is formulated as
    \begin{equation}
        \mathcal{L}_{\mathrm{temporal}}
        =
        \frac{1}{T}\sum_{i=1}^{T}
        w(t_i)\mathcal{L}_{\mathrm{DPO}}^{(i)}
        + \lambda_{\mathrm{SFT}}\mathcal{L}_{\mathrm{SFT}},
        \label{eq:temporal_dpo}
    \end{equation}
    where $T$ denotes the number of valid audio frames, $t_i$ is the timestamp of the $i$-th frame, and $\lambda_{\mathrm{SFT}}$ controls the strength of SFT regularization. The SFT objective remains active throughout the entire sequence, while the DPO contribution gradually decays within the dynamically sampled temporal window, providing stronger relative regularization for later segments.
    
    \item Semi-online DPO.
    Starting from the offline DPO checkpoint, we perform multiple rounds of semi-online DPO to further improve musicality and adherence to style prompts. In each round, we sample candidate songs from the current policy under diverse prompts and control conditions. We evaluate the candidates using multiple reward models and aggregate their scores through a weighted sum to account for both musicality and style consistency. Based on the aggregated scores, we construct preference pairs and rebalance their genre distribution to mitigate bias toward dominant musical styles. After each round of optimization, we refresh the preference dataset using the updated policy.
\end{itemize}

\paragraph{Group-Relative Degradation-Aware Optimization (GRDO).}
While temporal loss weighting in DPO mitigates the effects of error accumulation, it does not explicitly account for quality degradation within individual songs. To address this limitation, we introduce GRDO, which combines group-relative comparisons across candidates with intra-sequence degradation feedback.

Specifically, we sample multiple full-length songs for each prompt and partition each song into opening, middle, and ending segments. We compute group-relative advantages by comparing corresponding segments across candidates. Since such comparisons can overlook degradation shared by all candidates, we introduce a degradation feedback signal $D$, defined as the normalized quality difference between the ending and opening segments of each song, and incorporate it into the advantage of the ending segment. To stabilize optimization, we integrate the resulting advantages into fixed flow-matching velocity targets anchored to a frozen reference model.

Finally, we introduce a history bridge that routes degradation feedback from the ending segment to earlier patch predictions, enabling temporal credit assignment across segments and encouraging consistent quality throughout the song.

\section{Evaluation}

This section presents the experimental setup for text-to-music generation and reports the results of both objective and subjective evaluations. Overall, GroovaMusic outperforms representative open-source systems and achieves performance comparable to that of the leading commercial system evaluated. Ablation studies further examine the effects of different training stages and CoT variants on generation quality.

\subsection{Evaluation Setup}
\subsubsection{Task and Prompt Construction}
Text-to-music generation aims to synthesize a full-length song conditioned on a textual style prompt and its corresponding lyrics. Beyond overall musical and audio quality, the generated output is expected to adhere closely to both the specified musical style and the lyrical content.

To build the evaluation set, prompts are constructed in two stages using Qwen3.8-Max~\citep{qwen38max2026}. First, realistic user requests are generated to cover diverse attributes, including vocal gender, musical genre, mood, instrumentation, usage scenario, and lyrical theme. Second, these requests are converted into style descriptions compatible with the evaluated systems and paired with corresponding generated lyrics as inputs.

Through this pipeline, 160 prompts are constructed across eight musical styles: Pop, Hip-Hop/Rap, R\&B, Jazz, Rock, Electronic, Chinese Style, and Folk/Country. Each musical style includes ten songs in Chinese and ten in English, with male and female vocals equally represented.

\subsubsection{Compared Systems}

GroovaMusic is compared with nine music generation systems, including six commercial models and three open-source models. The commercial models include HappyShrimp 2.0~\citep{HappyShrimp}, Mureka V9.6~\citep{Mureka}, Suno V6.1~\citep{Suno}, Lyria 4~\citep{Lyria}, MiniMax V2.6~\citep{MiniMax}, and StepAudio 3 Music~\citep{feng2026stepaudio}. The open-source models include ACE Music V1 Flash~\citep{ACE-Music}, YuE2~\citep{yuan2026yue2}, and DiffRhythm 2~\citep{jiang2025diffrhythm}.

\subsubsection{Evaluation Metrics}

\begin{table}[!htb]
  \EvalTableSetup
  \captionsetup{justification=raggedright,singlelinecheck=false}
  \renewcommand{\arraystretch}{1.25}
  \renewcommand{\tabularxcolumn}[1]{m{#1}}
  \setlength{\tabcolsep}{3pt}
\caption{Objective comparison of GroovaMusic with commercial and open-source systems for text-to-music generation.
\textbf{Bold} and \underline{underlined} values denote the best and second-best results, respectively.
$\uparrow$ higher is better, $\downarrow$ lower is better.}
  \label{tab:groovamusic-objective-results}

  \newcommand{\ScoreHead}[1]{{\fontsize{8}{9.5}\selectfont\bfseries #1}}
\begin{tabularx}{\linewidth}{@{}l
    *{6}{>{\centering\arraybackslash}X}
    c
    c
    >{\centering\arraybackslash}m{28pt}@{}}
    
    \toprule
    & \multicolumn{2}{c}{\textbf{SongEval}}
    & \multicolumn{2}{c}{\textbf{SongBench}}
    & \multicolumn{2}{c}{\textbf{GroovaScore}}
    & \textbf{Audiobox}
    & \textbf{Alignment}
    & \textbf{Lyrics} \\
    \cmidrule(lr){2-3}
    \cmidrule(lr){4-5}
    \cmidrule(lr){6-7}
    \cmidrule(lr){8-8}
    \cmidrule(lr){9-9}
    \cmidrule(l){10-10}
    \textbf{System}
    & \ScoreHead{Mus.\,$\uparrow$} & \ScoreHead{Avg.\,$\uparrow$}
    & \ScoreHead{Mus.\,$\uparrow$} & \ScoreHead{Avg.\,$\uparrow$}
    & \ScoreHead{Overall\,$\uparrow$} & \ScoreHead{Avg.\,$\uparrow$}
    & \ScoreHead{PQ\,$\uparrow$}
    & \ScoreHead{MuQ-MuLan\,$\uparrow$}
    & \ScoreHead{PER\,$\downarrow$} \\
    \midrule
    \multicolumn{10}{@{}l@{}}{\color{black!60}\itshape Commercial systems} \\[1pt]
    HappyShrimp 2.0    & 4.3234 & 4.3518 & 5.4688 & 6.3979 & \textbf{3.7139} & \textbf{3.7604} & \underline{8.4050} & 0.4317 & \textbf{0.1370} \\
    Mureka V9.6        & 4.4434 & 4.4565 & 5.4642 & 6.3884 & \underline{3.6448} & \underline{3.7009} & \textbf{8.4061} & 0.4276 & 0.2300 \\
    Suno V6.1          & 4.3069 & 4.3382 & 5.5222 & 6.4481 & 3.5853 & 3.6146 & 8.3275 & \textbf{0.4955} & 0.1945 \\
    Lyria 4            & \textbf{4.5485} & \textbf{4.5783} & \underline{5.9061} & \underline{6.7244} & 3.5614 & 3.6432 & 8.3558 & 0.4557 & 0.1583 \\
    StepAudio 3 Music  & 4.2733 & 4.2994 & 5.4907 & 6.3853 & 3.2677 & 3.3488 & 8.3709 & 0.3503 & 0.2937 \\
    MiniMax V2.6       & 4.0972 & 4.1242 & 5.2761 & 6.1954 & 3.3191 & 3.4470 & 8.2569 & 0.3912 & 0.4532 \\
    \midrule
    
    \multicolumn{10}{@{}l@{}}{\color{black!60}\itshape Open-source systems} \\[1pt]
    ACE Music V1 Flash & 4.2357 & 4.2908 & 5.3073 & 6.1661 & 3.3518 & 3.4273 & 8.3305 & \underline{0.4804} & 0.2214 \\
    YuE2               & 4.2172 & 4.2359 & 5.4838 & 6.3045 & 3.3156 & 3.3979 & 8.2754 & 0.4388 & 0.3529 \\
    
    DiffRhythm 2       & 3.5601 & 3.5928 & 4.4438 & 5.1564 & 2.0636 & 2.1492 & 8.1653 & 0.3881 & 0.1485 \\
    
    \midrule
    \rowcolor{blue!5}
    \textbf{GroovaMusic (Ours)} & \underline{4.4694} & \underline{4.4925} & \textbf{5.9106} & \textbf{6.7269} & 3.5826 & 3.6426 & 8.3867 & 0.4229 & \underline{0.1372} \\
    \bottomrule
    \end{tabularx}

      \par\smallskip
      \noindent\parbox{\linewidth}{%
        \fontsize{8}{9.5}\selectfont
      \textit{Notes.} Mus.\ and Overall denote musicality and overall quality, respectively. Avg.\ is the mean score across each evaluator's dimensions. PQ stands for production quality and PER for phoneme error rate.}
    \end{table}

\paragraph{Objective metrics.}
Objective evaluation focuses on three aspects of generated songs,
namely musical quality, audio quality, and alignment with the
input conditions.
Musical quality is assessed using SongEval~\citep{yao2025songeval},
SongBench~\citep{wu2026songbench}, and
GroovaScore~\citep{wu2026groovascore}.
The evaluation considers the musicality scores from SongEval
and SongBench, the overall quality score from GroovaScore,
and the mean score across all dimensions of each evaluator.
Audio quality is measured using the Production Quality (PQ)
score from Audiobox Aesthetics~\citep{tjandra2025audiobox}.
Alignment is assessed using MuQ-MuLan similarity~\citep{muq}
to measure the semantic consistency between the input caption
and the generated music, and phoneme error rate (PER) to
evaluate lyrical accuracy.

\paragraph{Subjective metrics.}
Subjective evaluation focuses on musical quality and style consistency.
Following the GroovaScore evaluation framework~\citep{wu2026groovascore},
musical quality is assessed across five dimensions, including
melody, arrangement, singing, mixing, and overall quality (Overall).
Style consistency (Style) measures how closely the generated music
matches the style specified in the input prompt.
The average score (Avg.) is computed across all six dimensions.

\subsection{Objective Evaluation Results}
For each music generation system, objective evaluation is
conducted on 160 songs generated using the prompts constructed
as described above.
As shown in Table~\ref{tab:groovamusic-objective-results},
GroovaMusic outperforms all open-source baselines on eight
of the nine objective metrics. Among all evaluated systems,
including six commercial systems, GroovaMusic ranks first
on two metrics and second on three, demonstrating competitive
performance across multiple dimensions.

GroovaMusic performs particularly well in musical quality,
achieving the highest musicality and average scores on
SongBench and ranking second only to Lyria~4 on both
SongEval metrics. It also outperforms all open-source
baselines on both GroovaScore metrics. These results
highlight its ability to generate songs with consistently
high musical quality across different evaluators.
In terms of audio quality, GroovaMusic ranks third in PQ,
closely following Mureka~V9.6 and HappyShrimp~2.0.
For input alignment, GroovaMusic achieves the second-lowest
PER of 0.1372, closely matching HappyShrimp~2.0 (0.1370),
while maintaining caption--music alignment comparable to
that of Mureka~V9.6 and HappyShrimp~2.0.

\subsection{Subjective Evaluation Results}

\begin{table}[!htb]
\ifdefined\EvalTableSetup\EvalTableSetup\fi
\centering
\captionsetup{justification=raggedright,singlelinecheck=false}
\caption{Subjective comparison of GroovaMusic with commercial and open-source systems for text-to-music generation.
Values are reported as mean $\pm$ 95\% CI.
\textbf{Bold} and \underline{underlined} means rank first and second, respectively.
$\uparrow$ Higher is better.}
\label{tab:groovamusic-subjective-results}
\fontsize{8.5}{10.3}\selectfont
\renewcommand{\arraystretch}{1.25}
\renewcommand{\tabularxcolumn}[1]{m{#1}}
\setlength{\tabcolsep}{2pt}
\newcommand{\ListeningHead}[1]{%
  \makebox[\linewidth][c]{\fontsize{8}{9.5}\selectfont\bfseries #1\,$\uparrow$}}
\newcommand{\SongCI}[2]{%
  \resizebox{0.95\linewidth}{!}{#1\kern.075em\textcolor{black!77}{$\pm$\kern.075em#2}}}
\begin{tabularx}{\linewidth}{@{}l *{7}{>{\centering\arraybackslash}X}@{}}
\toprule
\textbf{System} & \ListeningHead{Melody} & \ListeningHead{Arrangement}
& \ListeningHead{Singing} & \ListeningHead{Mixing} & \ListeningHead{Overall}
& \ListeningHead{Style} & \ListeningHead{Avg.} \\
\midrule
\multicolumn{8}{@{}l@{}}{\color{black!60}\itshape Commercial systems} \\[1pt]
HappyShrimp 2.0
  & \SongCI{\underline{3.6582}}{0.0486} & \SongCI{\textbf{3.6387}}{0.0379} & \SongCI{3.5313}{0.0443}
  & \SongCI{\underline{3.3008}}{0.0513} & \SongCI{3.5391}{0.0307} & \SongCI{\textbf{4.0352}}{0.0524} & \SongCI{\textbf{3.6172}}{0.0302} \\
Mureka V9.6
  & \SongCI{\textbf{3.6615}}{0.0478} & \SongCI{\underline{3.6337}}{0.0431} & \SongCI{\underline{3.5382}}{0.0389}
  & \SongCI{\textbf{3.3343}}{0.0498} & \SongCI{\textbf{3.5833}}{0.0384} & \SongCI{3.9107}{0.1152} & \SongCI{\underline{3.6103}}{0.0451} \\
Suno V6.1
  & \SongCI{3.6016}{0.0307} & \SongCI{3.5759}{0.0393} & \SongCI{3.5357}{0.0312}
  & \SongCI{3.2868}{0.0572} & \SongCI{\underline{3.5480}}{0.0310} & \SongCI{3.9014}{0.0753} & \SongCI{3.5749}{0.0277} \\
Lyria 4
  & \SongCI{3.5052}{0.0284} & \SongCI{3.5231}{0.0314} & \SongCI{3.4858}{0.0418}
  & \SongCI{3.2009}{0.0441} & \SongCI{3.4881}{0.0238} & \SongCI{3.7872}{0.0781} & \SongCI{3.4984}{0.0287} \\
StepAudio 3 Music
  & \SongCI{3.5045}{0.0327} & \SongCI{3.4464}{0.0327} & \SongCI{3.4821}{0.0414}
  & \SongCI{3.2366}{0.0441} & \SongCI{3.4643}{0.0334} & \SongCI{3.8438}{0.0646} & \SongCI{3.4963}{0.0251} \\
MiniMax V2.6
  & \SongCI{3.4888}{0.0419} & \SongCI{3.4643}{0.0376} & \SongCI{3.4710}{0.0462}
  & \SongCI{3.2366}{0.0487} & \SongCI{3.4487}{0.0348} & \SongCI{3.8058}{0.0717} & \SongCI{3.4859}{0.0369} \\
\midrule
\multicolumn{8}{@{}l@{}}{\color{black!60}\itshape Open-source systems} \\[1pt]
ACE Music V1 Flash
  & \SongCI{3.4539}{0.0374} & \SongCI{3.3973}{0.0449} & \SongCI{3.3266}{0.0496}
  & \SongCI{2.9665}{0.0663} & \SongCI{3.3631}{0.0432} & \SongCI{3.8080}{0.0766} & \SongCI{3.3859}{0.0392} \\
YuE2
  & \SongCI{3.4531}{0.0374} & \SongCI{3.4598}{0.0358} & \SongCI{3.3973}{0.0559}
  & \SongCI{3.1674}{0.0700} & \SongCI{3.4107}{0.0307} & \SongCI{3.7879}{0.0884} & \SongCI{3.4460}{0.0354} \\
DiffRhythm 2
  & \SongCI{2.5781}{0.0686} & \SongCI{2.5938}{0.0704} & \SongCI{2.5469}{0.0664}
  & \SongCI{2.5000}{0.0431} & \SongCI{2.3594}{0.0719} & \SongCI{2.8750}{0.1150} & \SongCI{2.5755}{0.0615} \\
\midrule
\rowcolor{blue!5}
\textbf{GroovaMusic (Ours)}
  & \SongCI{3.5938}{0.0389} & \SongCI{3.5625}{0.0345} & \SongCI{\textbf{3.5580}}{0.0288}
  & \SongCI{3.2813}{0.0458} & \SongCI{3.5424}{0.0225} & \SongCI{\underline{3.9509}}{0.0764} & \SongCI{3.5815}{0.0278} \\
\bottomrule
\end{tabularx}
\end{table}

For subjective evaluation, 32 of the 160 prompts are selected
using stratified random sampling.
As shown in Table~\ref{tab:groovamusic-subjective-results},
GroovaMusic outperforms all open-source baselines across
all six evaluation dimensions. It ranks third in average
score among all evaluated systems, behind only
HappyShrimp~2.0 and Mureka~V9.6.
GroovaMusic achieves the highest rating in \textit{Singing}
and the second-highest in \textit{Style}, highlighting its
strengths in vocal performance and style consistency.
These two dimensions contribute to its slightly higher
average score than Suno~V6.1, while the two systems
perform comparably across the remaining four dimensions.

\subsection{Ablation Studies}
\textit{Effects of training stages.}
As shown in Table~\ref{tab:groovamusic-training-stage},
progressive training substantially improves the generation
quality of GroovaMusic.
SFT improves caption--music alignment and lyrical accuracy,
while DPO yields the largest gains in musical and audio
quality across all three aesthetic evaluators and Audiobox.
DPO also achieves the lowest PER among the training stages.
GRDO further improves all six musical quality metrics
and production quality, with modest reductions in alignment
and lyrical accuracy relative to DPO.
The smaller gains from GRDO may reflect diminishing returns, as DPO has already captured many of the musical preferences targeted by GRDO.
These results demonstrate the complementary contributions
of different training stages.

\textit{Effects of CoT removal and ABC polishing.}
Removing CoT at inference improves both SongBench metrics
but reduces performance on the remaining seven metrics.
In particular, PER increases from 0.1372 to 0.2091,
highlighting the importance of CoT for lyrical accuracy.
Polishing the ABC scores further improves most objective metrics over the GRDO configuration, suggesting that the quality of intermediate reasoning also contributes to the generation quality of GroovaMusic.
The gains are relatively modest, because the generated ABC notation is already of high quality, requiring only a few localized refinements that have limited impact on the overall musical quality.

\begin{table}[!h]
  \EvalTableSetup
  \captionsetup{justification=raggedright,singlelinecheck=false}
  \renewcommand{\arraystretch}{1.25}
  \renewcommand{\tabularxcolumn}[1]{m{#1}}
  \setlength{\tabcolsep}{3pt}
  \caption{Objective comparison of GroovaMusic across training stages and CoT variants for text-to-music generation.
  \textbf{Bold} and \underline{underlined} values denote the best and second-best reported results, respectively.
  $\uparrow$ higher is better, $\downarrow$ lower is better.}
  \label{tab:groovamusic-training-stage}

  \newcommand{\ScoreHead}[1]{{\fontsize{8}{9.5}\selectfont\bfseries #1}}
  \begin{tabularx}{\linewidth}{@{}l
    *{6}{>{\centering\arraybackslash}X}
    c
    c
    >{\centering\arraybackslash}m{28pt}@{}}

    \toprule
    & \multicolumn{2}{c}{\textbf{SongEval}}
    & \multicolumn{2}{c}{\textbf{SongBench}}
    & \multicolumn{2}{c}{\textbf{GroovaScore}}
    & \textbf{Audiobox}
    & \textbf{Alignment}
    & \textbf{Lyrics} \\
    \cmidrule(lr){2-3}
    \cmidrule(lr){4-5}
    \cmidrule(lr){6-7}
    \cmidrule(lr){8-8}
    \cmidrule(lr){9-9}
    \cmidrule(l){10-10}
    \textbf{Configuration}
    & \ScoreHead{Mus.\,$\uparrow$} & \ScoreHead{Avg.\,$\uparrow$}
    & \ScoreHead{Mus.\,$\uparrow$} & \ScoreHead{Avg.\,$\uparrow$}
    & \ScoreHead{Overall\,$\uparrow$} & \ScoreHead{Avg.\,$\uparrow$}
    & \ScoreHead{PQ\,$\uparrow$}
    & \ScoreHead{MuQ-MuLan\,$\uparrow$}
    & \ScoreHead{PER\,$\downarrow$} \\
    \midrule
    \multicolumn{10}{@{}l@{}}{
      \color{black!60}\itshape Training stages
    } \\[1pt]
    Pre-training
    & 4.3409 & 4.3688
    & 5.2352 & 6.0486
    & 3.2824 & 3.3900
    & 8.1927 & 0.4029 & 0.1756 \\
    \hspace*{1em}$+$ SFT
    & 4.3301 & 4.3602
    & 5.3764 & 6.2170
    & 3.3982 & 3.4861
    & 8.2535 & \underline{0.4277} & 0.1539 \\
    \hspace*{1em}$+$ DPO
    & \underline{4.4610} & 4.4809
    & 5.8543 & 6.6665
    & 3.5606 & 3.6213
    & 8.3852 & 0.4261 & \textbf{0.1101} \\
    \hspace*{1em}$+$ GRDO
    & \textbf{4.4694} & \textbf{4.4925}
    & 5.9106 & 6.7269
    & \underline{3.5826} & \underline{3.6426}
    & \underline{8.3867} & 0.4229 & 0.1372 \\
    \midrule
    \multicolumn{10}{@{}l@{}}{
      \color{black!60}\itshape CoT variants
    } \\[1pt]
    w/o CoT at inference
    & 4.4590 & \underline{4.4822}
    & \textbf{5.9987} & \textbf{6.8134}
    & 3.5798 & 3.6282
    & 8.3703 & 0.4159 & 0.2091 \\
    Polished ABC
    & 4.4375 & 4.4534
    & \underline{5.9447} & \underline{6.7491}
    & \textbf{3.6102} & \textbf{3.6590}
    & \textbf{8.3887} & \textbf{0.4410} & \underline{0.1299} \\
    \bottomrule
  \end{tabularx}

  \par\smallskip
  \noindent\parbox{\linewidth}{%
    \fontsize{8}{9.5}\selectfont
    \textit{Notes.} Metric definitions follow
    Table~\ref{tab:groovamusic-objective-results}.
    Each $+$ denotes an additional training stage applied
    to the preceding configuration.}
\vspace{-13pt}
\end{table}

\section{Conclusion}
\label{sec:conclusion}
We introduced GroovaMusic, an end-to-end agent that generates full-length songs from multimodal requests. Composer translates each request into a style prompt and structured lyrics and can generate and refine an ABC score to guide melody and harmony. Producer generates music autoregressively in a continuous latent space that preserves fine-grained acoustic detail. During pre-training, we introduce four auxiliary token prediction heads to provide multi-horizon semantic supervision for the causal language model's output hidden states. We also inject time-dependent noise into the flow head's acoustic history during both training and inference. During post-training, GRDO complements two-stage DPO by propagating feedback from later passages to earlier predictions. Across several aesthetic musical evaluation metrics, GroovaMusic outperforms open-source baselines and is competitive with the strongest proprietary system in our evaluation. The system streams high-fidelity music at 48~kHz with a TTFA of approximately 15s, or below 10s when an ABC score is available in advance.

\section{Limitations and Future Work}
\label{sec:limitation}
GroovaMusic has several limitations that warrant further investigation.

\noindent\textbf{Limited language coverage.}
GroovaMusic currently supports song generation in Chinese and English only. Future work will extend its multilingual capabilities by incorporating more linguistically diverse training data and improving the modeling of language-specific pronunciation, prosody, and lyric--melody alignment.

\noindent\textbf{Instrumental music generation.}
In its current version, GroovaMusic primarily focuses on vocal music and has yet to achieve comparable quality in instrumental music generation. Future work will explore dedicated training strategies and extend our symbolic planning framework to better capture melodic development, harmonic progression, and instrumental arrangements in the absence of lyrics and vocals.

\noindent\textbf{Limited self-improvement capability.} Composer currently lacks a mechanism to learn from generated audio. Inspired by recursive self-improvement (RSI), we will explore integrating an audio understanding model to evaluate how faithfully the generated music reflects user intent and provide feedback for Composer to iteratively improve its own planning and verification strategies.

\newpage

\bibliographystyle{antgroup}
\bibliography{reference}

\end{document}